\documentclass[pdflatex,sn-basic]{sn-jnl}
\usepackage[T1]{fontenc}
\usepackage[utf8]{inputenc}
\usepackage{graphicx}
\usepackage{booktabs}
\usepackage{amsmath,amssymb}
\usepackage{url}
\usepackage{hyperref}
\usepackage{xcolor}
\usepackage{array}

\newcommand{\ObsMonths}{11}
\newcommand{\ObsMonthsText}{eleven}
\newcommand{\ObsLastMonth}{November}
\newcommand{\ObsWindow}{January--\ObsLastMonth}
\newcommand{\ObsTotalMonths}{\number\numexpr132+\ObsMonths\relax}
\renewcommand{\orcidlogo}{\includegraphics[width=10pt]{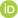}}

\definecolor{quantph}{HTML}{1F77B4}
\definecolor{meshall}{HTML}{FF7F0E}
\definecolor{csailg}{HTML}{2CA02C}

\begin{document}
\title[Solo-authored arXiv preprints across physics subfields]{Solo-authored arXiv preprints across physics subfields: Heterogeneous trends and longitudinal author-name histories (2015--2026)}
\author*[1]{\fnm{Claudio} \sur{Guarcello}\,\orcid{https://orcid.org/0000-0002-3683-2509}}\email{cguarcello@unisa.it}
\affil*[1]{\orgdiv{Department of Physics ``E. R. Caianiello''}, \orgname{University of Salerno}, \orgaddress{\city{Fisciano}, \country{Italy}}}
\abstract{Recent studies have documented a renewed rise in solo-authored scientific output. We investigate how this increase varies across research fields and examine the publication histories of the author names contributing to it. We analyze 521,116 arXiv preprints in ten selected subject groups from January 2015 to \ObsLastMonth{} 2026 and reconstruct the publication histories of author names associated with 15,176 solo-authored preprints in \texttt{quant-ph} and \nolinkurl{cond-mat.mes-hall}. We identify statistically significant changes in solo-authorship trends in seven of the ten category groups investigated. In five of these groups, the results remain robust to alternative choices in the statistical analysis. In both subfields, author names with a history of solo authorship contribute most to the growth in solo-authored preprints from 2025 to 2026. At the same time, the share of solo-authored preprints associated with previously collaborative author names increases. Although first-time solo submissions become more frequent, their number grows more slowly than the overall number of solo-authored preprints. In quantum physics, the relative frequency of first-time solo submissions had already increased before late 2022. Excluding potential collective signatures from the count of solo-authored preprints does not change the main statistical findings, but substantially lowers the estimated solo-authorship share in experimental high-energy physics. Our findings show that the growth in solo-authored preprints reflects changes in the contributions of author names with different publication histories. However, they do not establish changes in individual researchers' publishing behavior or a causal role for generative AI.
}

\keywords{Solo authorship, arXiv preprints, Scholarly communication, Bibliometrics, Authorship dynamics, Generative AI}
\maketitle
\section{Introduction}
Scientific collaboration has become increasingly common over the past few decades. Large-scale bibliometric studies show that research teams have grown and coauthored work has become more frequent across disciplines \citep{Wuchty2007,Leahey2016}. Using Scopus records extending to 2020, Thelwall and Maflahi found increasing coauthorship across 27 broad and 332 narrow subject fields \citep{ThelwallMaflahi2022}. Studies of journal publications have also reported a decline in the share of single-author articles, although the extent of this decline varies considerably across disciplines \citep{Abt2007,Praus2025}. These findings provide a useful reference for interpreting the recent increase in solo authorship. However, trends in journal articles do not necessarily apply to preprints, since repositories differ from journals in their coverage and dissemination practices.

Other studies have examined solo authorship from the perspective of individual researchers. Kwiek and Roszka studied the solo publications of individual researchers, while Lazebnik and Rosenfeld examined how solo authorship evolves across scholars and disciplines \citep{KwiekRoszka2022,Lazebnik2025}. More recently, Matsui analyzed over 300 million OpenAlex records across 26 fields and reported a partial reversal of the historical decline in solo authorship, including changes among authors who had previously published only in collaboration \citep{Matsui2026}. Both the recent recovery of solo authorship and the importance of earlier collaborative records have therefore been recognized in the literature. However, the share of solo publications, the likelihood that an individual publishes alone, and the publication histories of the names appearing on solo papers are different quantities. They need not evolve in the same way.

The arXiv archive offers a complementary perspective. Preprints can be dated by their first submission, independently of whether they subsequently appear in a peer-reviewed journal \citep{Ginsparg2011}. Contaldi examined changes in submission volumes and solo authorship across arXiv, finding particularly large increases in several theoretical fields during 2026 \citep{Contaldi2026}. Alsudais reported a reversal of the long-term decline in the share of solo-authored preprints. Most of the recent increase reflects changes within broad subject areas rather than changes in their relative sizes. This result is robust to the choice of metadata snapshot and to the treatment of collective author entries \citep{Alsudais2026}.

These studies raise two further questions. First, trends within individual physics subfields may differ considerably from those observed in broad subject areas. Second, an increase in the number or share of solo preprints tells us little about the earlier publication histories of the names contributing to it. In particular, how much of the increase comes from names that already appear on solo preprints, from names previously seen only on coauthored preprints, or from names not previously recorded on arXiv?

The spread of generative artificial intelligence provides a possible context for these changes. Studies of scientific writing have documented linguistic changes after 2022 and reported increasing estimates of the use of large language models (LLMs) to modify scientific texts, including arXiv preprints \citep{Bao2025,Liang2025}. Such estimates do not tell us whether a particular solo preprint involved an LLM, whether the research was conducted independently, or whether AI caused a change in authorship. Our data do not measure AI use, and we do not interpret a coincidence in timing as evidence that AI has replaced human collaborators.

We address two questions: \emph{(i)} how does the monthly share of solo-authored preprints evolve across selected physics subfields and comparison groups, particularly in recent years; and \emph{(ii)} what publication histories are associated with the author names on solo preprints in two of these subfields? For the second question, we classify names according to their arXiv records at the start of each year. We distinguish names with earlier solo submissions, names with earlier coauthored submissions but no solo submissions, and names with no earlier arXiv record. We also identify the first recorded solo submission of each normalized author name, using its actual submission date. In this way, we distinguish the growth in solo-preprint output from changes in the contributions of names with different publication histories and from the number of first-time solo submissions.

We analyze ten mutually exclusive groups defined by their primary arXiv categories, from January 2015 to \ObsLastMonth{} 2026. For solo preprints in \texttt{quant-ph} and \nolinkurl{cond-mat.mes-hall}, we examine earlier records across the entire archive. The observation window covers all months of 2015--2025 and \ObsWindow{} 2026. The available metadata do not uniquely identify individual researchers: different people may share a name, and the same person may publish under different names \citep{SmalheiserTorvik2009}. Our aim is therefore not to establish the recent rise in solo authorship, which has already been documented, but to understand how it varies among subfields and how it relates to earlier publication histories. These results cannot establish changes in individual researchers' behavior, research quality, or the causal effect of generative AI.

\section{Data and operational definitions}\label{sec:data}
\subsection{Source, coverage, and groups}
We use the \emph{Cornell University arXiv Dataset}, available through Kaggle \citep{CornellArxivDataset}. It contains arXiv identifiers, authors, categories, and version histories. Of the 3,283,256 records examined, 521,116 have a first-submission date between January 2015 and \ObsLastMonth{} 2026 and belong to the selected groups. The processing diagnostics found no selected records without a version-1 date or a parseable author count. Each group contains \ObsTotalMonths{} observed months. Annual summaries cover all twelve months in 2015--2025 and \ObsWindow{} 2026. For comparisons across years over the same calendar months, we consider the first $M=\ObsMonths$ months of each year, corresponding to \ObsWindow{}. \ifnum\ObsMonths<12\relax We do not extrapolate beyond the observed months.\fi

The dataset accessed on 6 December 2026 includes preprints submitted through 3 December. We therefore consider \ObsLastMonth{} 2026 to be reasonably well covered, although some late records may still be missing. We also compared this dataset with an earlier snapshot to assess the stability of our results. Over the common period from January 2015 to October 2026, updating the dataset changes both the total number of preprints and the number of preprints with a single author entry by only about 0.02\%. Moreover, the monthly counts of first-time solo submissions remain unchanged.

We assign each preprint to the first category in the snapshot's category list, which we treat as its primary subject label. Thus, a preprint contributes to at most one group. We map \texttt{math.MP} to \texttt{math-ph} and combine \texttt{cs.AI} and \texttt{cs.LG} without double counting. The category labels and author lists are those in the snapshot. We cannot fully reconstruct later changes in category assignment or recover the authors listed on each version of a preprint. The date of first submission therefore does not guarantee that the recorded category and authors are those of the first version.

We initially selected five groups: \nolinkurl{cond-mat.supr-con}, \nolinkurl{cond-mat.mes-hall}, \texttt{quant-ph}, \texttt{math-ph}, and \texttt{hep-th}. For comparison, we also include \nolinkurl{cond-mat.stat-mech}, \nolinkurl{cond-mat.str-el}, \nolinkurl{cond-mat.mtrl-sci}, \texttt{hep-ex}, and the combined group \texttt{cs.AI+cs.LG}. These groups were chosen for comparison and do not form a representative sample of physics or of arXiv. The records are arXiv submissions, not necessarily published journal articles. For the analysis of publication histories, we focus on two of the initial groups with large recent increases but different earlier trends.

\subsection{Indicators and monthly smoothing}
Let $N_{c,t}$ denote the number of preprints first submitted in category $c$ during month $t$, and $S_{c,t}$ the subset with exactly one entry in the structured author list. We define the monthly fraction $p_{c,t}$ and the corresponding percentage $P_{c,t}$ of solo-authored preprints as
\begin{equation}\label{eq:solo}
 p_{c,t}=\frac{S_{c,t}}{N_{c,t}},\qquad\text{and}\qquad
 P_{c,t}=100\,p_{c,t}\,.
\end{equation}
To make the long-term trends easier to see, we also plot the share over the preceding twelve months,
\begin{equation}\label{eq:rolling}
 \overline{P}^{(12)}_{c,t}=100\,
 \frac{\sum_{j=0}^{11} S_{c,t-j}}{\sum_{j=0}^{11}N_{c,t-j}}\,,
\end{equation}
which is available after twelve observed months. This is a weighted share, not the arithmetic mean of the twelve monthly percentages. The final value covers the twelve months ending in the last observed month and does not require extrapolation.

\subsection{Sensitivity to collective bylines}\label{sec:collective-method}
Our main analysis uses the definition in Eq.~\eqref{eq:solo}: we count a preprint as solo-authored if its structured author list contains exactly one entry. However, a single entry may identify a collaboration rather than a person. To assess the effect of such entries, we use two alternative screening rules:

\begin{itemize}
\item \textit{Strict}: This rule follows \citet{Alsudais2026}. It ignores capitalization and flags an author string containing the whole word ``collaboration'' or ``consortium'', or a phrase such as ``for the'', ``on behalf of'', or ``for'', followed by ``collaboration'', ``group'', ``team'', or ``consortium''. We use the raw author string, or the sole parsed author entry if the raw string is unavailable.

\item \textit{Broad}: This rule includes all strict matches and searches both the raw and parsed strings for the following words or phrases: ``collaboration'', ``collaborations'', ``consortium'', ``working group'', ``team'', ``experiment'', ``survey'', ``collaborative'', ``scientific collaboration'', ``group of'', ``project'', and ``group''. We apply Unicode NFKC normalization, standardize whitespace, ignore capitalization, and check for phrases indicating that an author writes on behalf of a group.
\end{itemize}

Both rules identify potential collective signatures rather than confirmed group authorship. For example, a group name may simply be part of an individual's affiliation.

Let $G^{(k)}_{c,t}$ be the number of preprints with a single author entry flagged by rule $k$ in category $c$ during month $t$. The corrected monthly percentage is
\begin{equation}\label{eq:collective}
 P^{(k)}_{c,t}=100\frac{S_{c,t}-G^{(k)}_{c,t}}{N_{c,t}}\,,
 \qquad k\in\{\mathrm{strict},\mathrm{broad}\}.
\end{equation}
Similarly, the corrected percentage calculated over the preceding twelve months is
\begin{equation}\label{eq:collective-rolling}
 \overline{P}^{(12,k)}_{c,t}=100
 \frac{\sum_{j=0}^{11}\left[S_{c,t-j}-G^{(k)}_{c,t-j}\right]}
 {\sum_{j=0}^{11}N_{c,t-j}}\,.
\end{equation}

The flagged preprints are no longer counted as solo-authored, but remain in the total number of preprints. For each rule, we repeat the statistical analysis to assess whether the exclusion of potential collective signatures affects our main findings. This analysis is independent of the screening used to reconstruct author-name histories.

\section{Results}\label{sec:results}
\subsection{Monthly descriptive trends}\label{sec:descriptive}
\begin{figure}[!ht]
 \centering
 \includegraphics[width=0.875\textwidth,keepaspectratio]{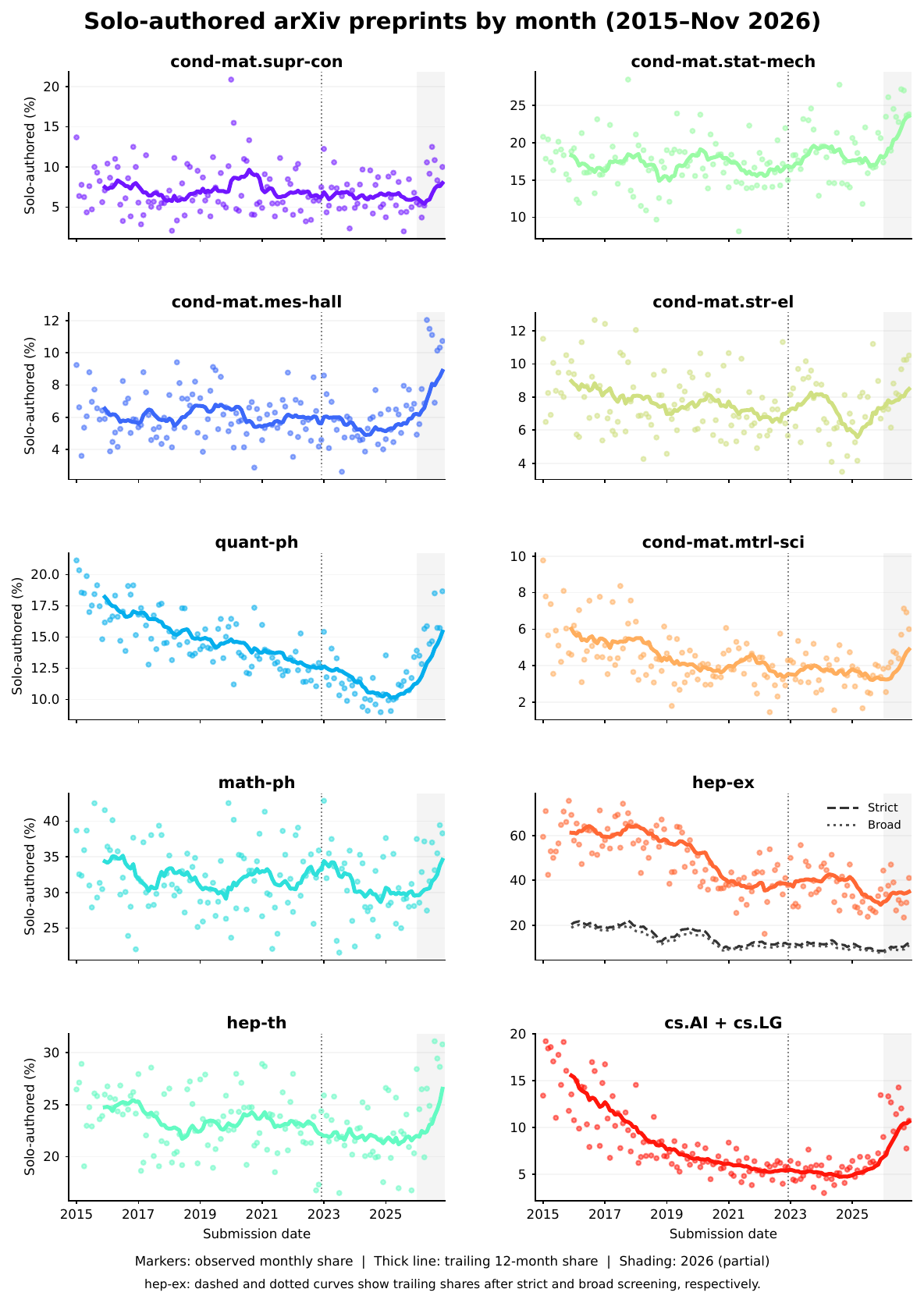}
 \caption{\textbf{Monthly share of preprints with one recorded author entry, January 2015--\ObsLastMonth{} 2026.}
Small markers show the monthly percentages $P_{c,t}$ (Eq.~\eqref{eq:solo}), while thick lines show the percentages calculated over the preceding twelve months, $\overline{P}^{(12)}_{c,t}$ (Eq.~\eqref{eq:rolling}).
 The vertical dotted line marks late 2022 for reference, and the shaded region indicates the observed part of 2026. Category labels are those in the metadata snapshot. In \texttt{hep-ex}, the additional dashed and dotted curves show the corrected twelve-month percentages $\overline{P}^{(12,k)}_{c,t}$ (Eq.~\eqref{eq:collective-rolling}), for the strict and broad rules, respectively.}
 \label{fig:monthly}
\end{figure}

Figure~\ref{fig:monthly} shows the monthly shares and the corresponding trailing 12-month shares. Each point represents one month, although the horizontal axis is labeled by year. The vertical grey line marks December 2022, around the public release of ChatGPT. It is included for reference and does not indicate a fitted change point.

\noindent In \texttt{quant-ph}, the share of solo-authored preprints declines over much of 2015--2024 and then rises sharply. In \nolinkurl{cond-mat.mes-hall}, the earlier trend is nearly flat, followed by a marked increase toward the end of the observation period. In contrast, the share in \nolinkurl{cond-mat.supr-con} fluctuates within a relatively narrow range, and the recent rise is less clearly distinguishable from earlier fluctuations. Among the comparison groups, \texttt{cs.AI+cs.LG} shows the clearest long-term decline followed by a strong recovery, while \nolinkurl{cond-mat.stat-mech} shows an increase in the most recent months. The monthly data also show how much these shares fluctuate over short periods. The smoothed curves alone, however, cannot establish whether a change in trend is statistically significant.

Comparing the same months of 2025 and 2026 gives an indication of the magnitude of the recent increase. Over \ObsWindow{}, the share in \texttt{quant-ph} rises from 1,175/10,696 (10.99\%) in 2025 to 2,380/15,255 (15.60\%) in 2026. In \nolinkurl{cond-mat.mes-hall}, it rises from 191/3,122 (6.12\%) to 328/3,623 (9.05\%). These increases of 4.62 and 2.94 percentage points, respectively (before rounding), show that the growth in solo preprints cannot be explained solely by an increase in the total number of submissions. The share rises in all ten groups between the two periods. This comparison alone does not establish a sustained change in trend.

\subsection{Exploratory segmented analysis}\label{sec:changepoint}

\begin{figure}[!t]
 \centering
 \includegraphics[width=\textwidth,height=.77\textheight,keepaspectratio]{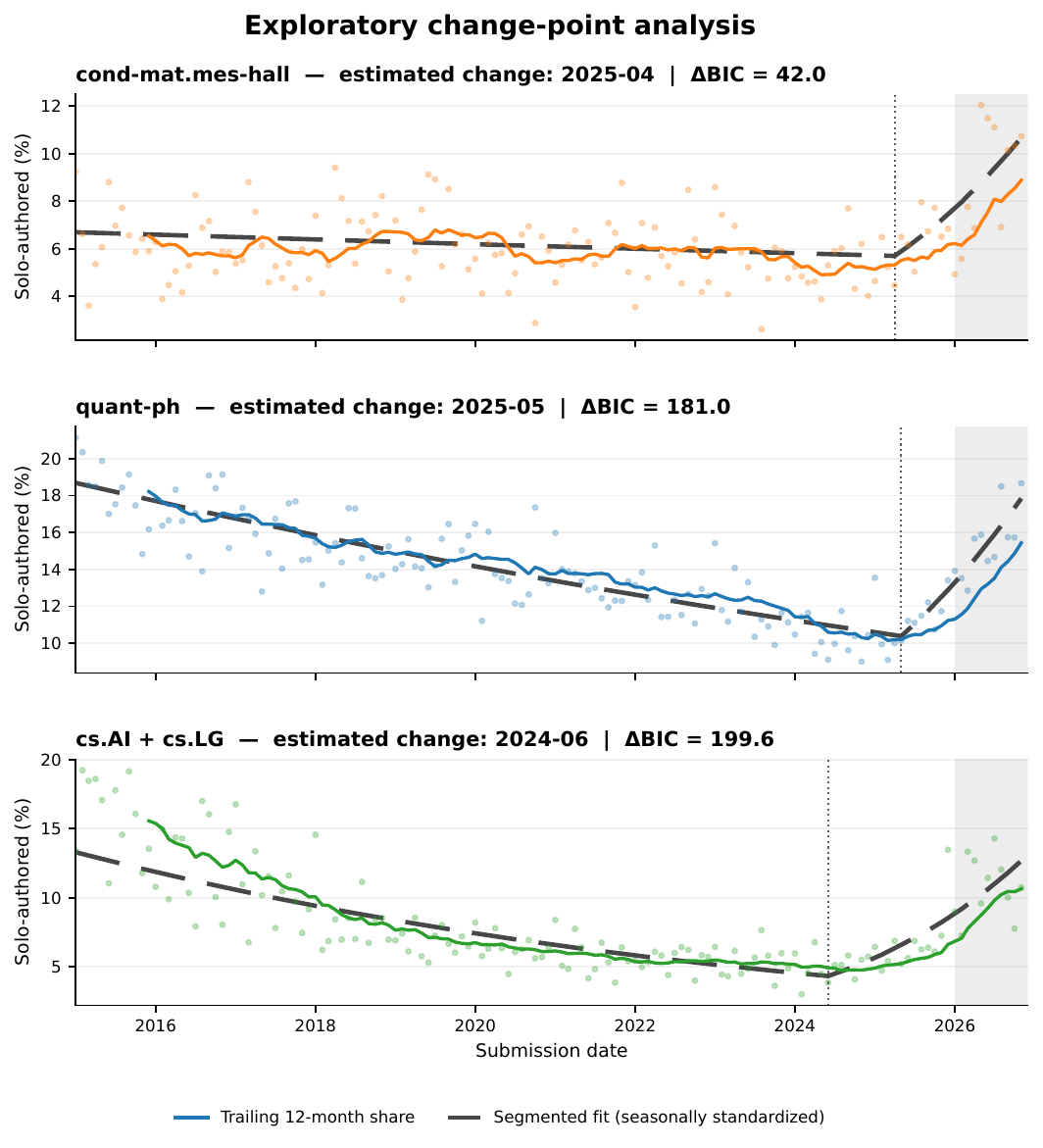}
\caption{\textbf{Segmented fits allowing one change in slope for three selected subject groups.} From top to bottom: \nolinkurl{cond-mat.mes-hall}, \texttt{quant-ph}, and \texttt{cs.AI+cs.LG}. Faint points show the monthly percentages $P_{c,t}$, solid colored curves the trailing twelve-month percentages $\overline{P}^{(12)}_{c,t}$, and long-dashed dark-grey curves the seasonally standardized weighted-logit fits obtained with the alternative model defined in Eq.~\eqref{fcalternative}. Vertical dotted lines mark the estimated change points $\tau_c$. The shaded regions indicate the observed part of 2026.} \label{fig:segmented}
\end{figure}

The temporal evolution of the solo-authorship percentages shown in Fig.~\ref{fig:monthly} suggests changes in trend in several subject groups. To investigate these changes, we estimate the date at which the slope changes in each group and assess whether introducing such a change significantly improves the description of the data. The results of this analysis are summarized in Table~\ref{tab:breaks}, while Fig.~\ref{fig:segmented} illustrates the corresponding fits for three selected groups.

For this analysis, we use the original monthly data rather than the smoothed curves. Since the total number of preprints varies from month to month, the monthly percentages have different statistical uncertainties.
Rather than fitting the monthly fraction $p_{c,t}$ defined in Eq.~\eqref{eq:solo} directly, we consider the corresponding \emph{odds}, $p_{c,t}/(1-p_{c,t})$, which express the ratio between solo and non-solo preprint counts. We then take the logarithm of this ratio (the \emph{log-odds}, also known as the \emph{logit}), thereby transforming a fraction bounded between zero and one into an unbounded real variable suitable for linear regression. To avoid singularities when $p_{c,t}=0$ or $p_{c,t}=1$, we add $1/2$ to both the solo and non-solo preprint counts, obtaining the corrected fraction
\begin{equation}
 \widetilde{p}_{c,t}=\frac{S_{c,t}+1/2}{N_{c,t}+1}\,.
\end{equation}
The corresponding log-odds and their statistical weights are
\begin{equation}\label{eq:logit}
 y_{c,t}=\log\left(\frac{\widetilde{p}_{c,t}}{1-\widetilde{p}_{c,t}}\right),
 \qquad
 w_{c,t}=(N_{c,t}+1)\widetilde{p}_{c,t}(1-\widetilde{p}_{c,t})\,.
\end{equation}
The weight $w_{c,t}$ approximates the inverse sampling variance of $y_{c,t}$ under a binomial approximation. In this way, the least-squares fit accounts for the different statistical uncertainties of the monthly data.

For each category, we compare two models describing the temporal evolution of the log-odds $y_{c,t}$:

\begin{itemize}
\item \textbf{Null model}: a single linear trend over the entire observation period,
\begin{equation}\label{fcnull}
 f_c^{(0)}(t)=a_c+b_ct+s_c(t)\,.
\end{equation}
\item \textbf{Alternative model}: a continuous piecewise-linear trend allowing a change in slope at time $\tau_c$,
\begin{equation}\label{fcalternative}
 f_c^{(1)}(t)=a_c+b_ct+s_c(t)+d_c\max(0,t-\tau_c)\,.
\end{equation}
\end{itemize}

Here, $t$ is measured in years and $s_c(t)$ accounts for possible seasonal variations through eleven month-of-year indicators, with one month taken as a reference. In the alternative model, the slope of the underlying trend is $b_c$ before $\tau_c$ and $b_c+d_c$ afterwards.

Both models are fitted using the weights $w_{c,t}$ defined in Eq.~\eqref{eq:logit}. Let $Q_0$ denote the weighted residual sum of squares for the null model and $Q_1(\tau)$ that for the alternative model with a change point at time $\tau$. For each category, we explore all candidate months between January 2018 and \ObsLastMonth{} 2025, leaving at least twelve observed months after the change point. The estimated change point $\tau_c$ is the date that minimizes $Q_1(\tau)$, and we denote the corresponding minimum by $Q_1=Q_1(\tau_c)$.

Having determined the best-fitting change point, we first assess whether the improvement in the fit justifies the introduction of two additional parameters, $d_c$ and $\tau_c$. For this purpose, we use the \emph{Bayesian information criterion} (BIC) \citep{Schwarz1978}, which takes into account both the quality of the fit and the number of fitted parameters. For our weighted regression, we use the expression
\begin{equation}\label{eq:bic}
 \mathrm{BIC}=n\log\left(\frac{Q}{n}\right)+K\log n\,,
\end{equation}
up to terms common to both models, where $n=\ObsTotalMonths$ is the number of monthly observations, $Q$ is the weighted residual sum of squares, and $K$ is the number of fitted model parameters. Since the alternative model contains two additional parameters, we obtain
\begin{equation}\label{eq:delta-bic}
 \Delta\mathrm{BIC}=\mathrm{BIC}_{\mathrm{null}}-\mathrm{BIC}_{\mathrm{alternative}}
 =n\log\left(\frac{Q_0}{Q_1}\right)-2\log n\,.
\end{equation}
Positive values of $\Delta\mathrm{BIC}$ favor the model with a change in slope, while negative values favor the model with a single linear trend. This expression provides an approximate criterion for model comparison based on the regression of the log-odds, rather than on an exact binomial likelihood.

The next step is to assess the statistical significance of the observed improvement in the fit. In particular, we wish to establish how often an improvement at least as large as that observed could arise from fluctuations in the data even in the absence of a change in slope. Since the change point is selected by exploring several possible dates, rather than being fixed in advance, the statistical test must account for the entire search.

For a given candidate date $\tau$, we quantify the improvement of the fit using the standard $F$-statistic for comparing two nested regression models,
\begin{equation}\label{eq:f-statistic}
 F(\tau)=\frac{\left[Q_0-Q_1(\tau)\right]/(k_1-k_0)}{Q_1(\tau)/(n-k_1)}\,,
\end{equation}
where $k_0$ and $k_1$ are the numbers of regression coefficients in the null and alternative models, respectively. In our case, $k_0=13$, accounting for the intercept $a_c$, the slope $b_c$, and the eleven coefficients describing seasonal variations. For a fixed change point $\tau$, the alternative model contains one additional regression coefficient, $d_c$, describing the change in slope, so that $k_1=k_0+1=14$. Since the change point is unknown, we consider the maximum value over all candidate dates, following the supremum-$F$ approach to testing for structural changes in regression models \citep{Andrews1993},
\begin{equation}\label{eq:scan-statistic}
 T=\max_{\tau}F(\tau)\,.
\end{equation}
Since $T$ is obtained by maximizing $F(\tau)$ over several candidate dates, its distribution under the null hypothesis is not given by the conventional $F$ distribution. We therefore estimate this distribution numerically by generating $B=2500$ synthetic time series under the null model. The idea is to preserve the underlying trend described by the null model while introducing fluctuations with statistical properties similar to those observed in the original data.
For this purpose, we consider the weighted residuals of the null fit,
\begin{equation}\label{eq:weighted-residuals}
 r_{c,t}=\sqrt{w_{c,t}}\left[y_{c,t}-\widehat{f}_c^{(0)}(t)\right]\,,
\end{equation}
where $\widehat{f}_c^{(0)}(t)$ denotes the null model defined in Eq.~\eqref{fcnull}, evaluated using the coefficients obtained from the weighted least-squares fit.
Rather than randomly resampling individual residuals, we resample consecutive blocks of length $L=12$ months to partially preserve their temporal correlations. We use circular moving-block bootstrap sampling \citep{Kunsch1989}, which allows blocks to extend from the end of the time series to its beginning.

For each bootstrap replicate, we retain the original regression design and statistical weights. We remove from the resampled residuals any component that can be described by the null-model predictors in the weighted regression space. We then repeat the entire change-point search and calculate the corresponding value of $T$.

Let $T_{\mathrm{obs}}$ denote the value obtained from the original data. By comparing this value with those obtained from the synthetic time series, we estimate how often statistical fluctuations alone can produce an apparent change in slope at least as pronounced, according to our test statistic, as that observed in the original data. If this occurs in $b$ out of the $B$ bootstrap replicates, the estimated p-value is
\begin{equation}\label{eq:bootstrap-p}
 p=\frac{b+1}{B+1}\,.
\end{equation}
This procedure assumes that the weighted residuals are approximately stationary and weakly dependent in time. Its reliability may therefore be affected by strong departures from these assumptions.

The entire procedure described above is performed separately for each of the ten subject groups, yielding a change-point estimate, a value of $\Delta\mathrm{BIC}$, and a p-value for each group. Since we perform ten statistical tests, we apply Holm's correction to the resulting p-values \citep{Holm1979}. This procedure ranks the p-values in ascending order and applies progressively less restrictive significance thresholds, thereby controlling the overall probability of obtaining at least one false positive.

The analysis is exploratory and depends on the model assumptions. It neither identifies the cause of a change in slope nor provides a confidence interval for its date. To assess the robustness of our results, we repeat the analysis for different bootstrap block lengths ($L=6$, 18, and 24 months), keeping the minimum number of observed months after the change point fixed at twelve. We also consider minimum intervals of 18 and 24 months after the change point, keeping $L=12$ months. Each configuration uses $B=2500$ bootstrap replicates and the same Holm correction across the ten subject groups. These additional analyses assess the sensitivity of our results to the methodological choices and should not be regarded as independent confirmatory tests.

Table~\ref{tab:breaks} summarizes the results of the analysis for the ten subject groups. For each group, the estimated change point $\tau_c$ indicates the month at which the alternative model provides the best fit. The value of $\Delta\mathrm{BIC}$ indicates whether and to what extent the model with a change in slope is favored over the null model. As a general guideline, positive values of $\Delta\mathrm{BIC}$ in the ranges 0--2, 2--6, 6--10, and above 10 are commonly interpreted as negligible, positive, strong, and very strong evidence in favor of the alternative model, respectively \citep{KassRaftery1995}. These ranges are indicative and should not be interpreted as statistical significance thresholds. Statistical significance is instead assessed using the Holm-adjusted p-value, with a threshold of 0.05. Note that an estimated change point is obtained for each group, even when there is insufficient statistical evidence for a change in slope.

\begin{table}[!htbp]
 \centering\small
 \caption{Results of the exploratory analysis allowing one change in slope, based on \ObsTotalMonths{} months per category. The last column gives the approximate bootstrap p-value after Holm correction across all ten groups. An asterisk marks a break at the latest allowed month (\ObsLastMonth{} 2025), for which the estimated date is particularly uncertain. Positive $\Delta\mathrm{BIC}$ favors the segmented fit. Colored subject-group labels correspond to the colors of the curves shown in Fig.~\ref{fig:segmented}. Boldface indicates statistically significant results after Holm's correction ($p_{\mathrm{adj}}<0.05$).}\label{tab:breaks}
\begin{tabular}{@{}lrrr@{}}
\toprule
Subject group & Estimated change point $\tau_c$ & $\Delta$BIC & Holm-adjusted $p_{\mathrm{adj}}$ \\
\midrule
\nolinkurl{cond-mat.supr-con} & 2025-11$^{*}$\hspace*{33pt} & 0.2 & 0.0684 \\
\textcolor{meshall}{\nolinkurl{cond-mat.mes-hall}} & 2025-04\hspace*{38pt} & 42.0 & \textbf{0.0072} \\
\textcolor{quantph}{\texttt{quant-ph}} & 2025-05\hspace*{38pt} & 181.0 & \textbf{0.0040} \\
\texttt{math-ph} & 2025-11$^{*}$\hspace*{33pt} & 7.6 & \textbf{0.0400} \\
\texttt{hep-th} & 2025-11$^{*}$\hspace*{33pt} & 49.0 & \textbf{0.0040} \\
\nolinkurl{cond-mat.stat-mech} & 2025-08\hspace*{38pt} & 20.1 & \textbf{0.0340} \\
\nolinkurl{cond-mat.str-el} & 2025-01\hspace*{38pt} & 7.2 & 0.0684 \\
\nolinkurl{cond-mat.mtrl-sci} & 2025-11$^{*}$\hspace*{33pt} & 47.4 & \textbf{0.0056} \\
\texttt{hep-ex} & 2021-08\hspace*{38pt} & $-2.9$ & 0.4082 \\
\textcolor{csailg}{\texttt{cs.AI+cs.LG}} & 2024-06\hspace*{38pt} & 199.6 & \textbf{0.0040} \\
\bottomrule
\end{tabular}
\end{table}

As reported in Table~\ref{tab:breaks}, seven of the ten subject groups show a statistically significant change in slope, with Holm-adjusted p-values below 0.05. However, both the strength of the evidence in favor of the alternative model and the estimated dates of the change points differ considerably across groups.

Particularly interesting is the comparison between \texttt{quant-ph}, \nolinkurl{cond-mat.mes-hall}, and \nolinkurl{cond-mat.supr-con} (Table~\ref{tab:breaks}). The fitted curves for the first two subfields are shown in Fig.~\ref{fig:segmented}. In \texttt{quant-ph} and \nolinkurl{cond-mat.mes-hall}, the estimated change points are May 2025 and April 2025, respectively. In both cases, the values of $\Delta\mathrm{BIC}$ (181.0 and 42.0, respectively) indicate very strong evidence in favor of the model with a change in slope. The corresponding Holm-adjusted p-values (0.0040 and 0.0072) also indicate that these changes are statistically significant. In contrast, for \nolinkurl{cond-mat.supr-con}, neither $\Delta\mathrm{BIC}=0.2$ nor the adjusted p-value of 0.0684 provides substantial support for a change in slope. This comparison illustrates how the recent evolution of solo authorship differs even among closely related areas of physics.

Among the other subject groups, \texttt{cs.AI+cs.LG} (Fig.~\ref{fig:segmented}) exhibits a particularly large value of $\Delta\mathrm{BIC}=199.6$, with an estimated change point in June 2024, earlier than those obtained for most other groups. An interesting case is \nolinkurl{cond-mat.str-el}, for which the BIC favors the alternative model ($\Delta\mathrm{BIC}=7.2$), although the change in slope is not statistically significant after Holm's correction ($p_{\mathrm{adj}}=0.0684$).

The estimated change points should not be interpreted as precise transition dates. In \texttt{math-ph}, \texttt{hep-th}, and \nolinkurl{cond-mat.mtrl-sci}, as well as in the non-significant case of \nolinkurl{cond-mat.supr-con}, the estimated change point coincides with the latest allowed month, \ObsLastMonth{} 2025. These cases are marked with an asterisk in Table~\ref{tab:breaks}. The estimated dates may therefore change as additional monthly data become available or as the allowed search interval is modified. More generally, the identification of a change point does not establish its underlying cause. As an additional sensitivity check, we also perform fits with the change point fixed at January 2025.

We now discuss the results of the robustness checks introduced above, in which we vary the bootstrap block length $L$ and the minimum number of observed months after the change point. Including the reference configuration used in Table~\ref{tab:breaks}, we compare six different configurations.

Depending on the configuration, the number of statistically significant groups ranges from five to eight. However, five groups (\texttt{quant-ph}, \nolinkurl{cond-mat.mes-hall}, \texttt{hep-th}, \nolinkurl{cond-mat.mtrl-sci}, and \texttt{cs.AI+cs.LG}) remain statistically significant in all six configurations.

In particular, the results for the two subfields selected for the study of publication histories are robust to all the methodological variations considered here. For \texttt{quant-ph}, the adjusted p-value remains equal to 0.0040, which corresponds, to the reported precision, to the lowest attainable Holm-adjusted p-value for ten tests with $B=2500$ bootstrap replicates, namely $10/(B+1)$. For \nolinkurl{cond-mat.mes-hall}, the adjusted p-value varies between 0.0048 and 0.0120, remaining well below the significance threshold of 0.05. In contrast, the statistical significance of the changes in \texttt{math-ph} and \nolinkurl{cond-mat.stat-mech} depends on the configuration, while \nolinkurl{cond-mat.str-el} is significant only for a bootstrap block length of $L=6$ months.

We also examine how restricting the search interval affects the estimated change points. When we require at least 24 observed months after the change point, the latest allowed date becomes \ObsLastMonth{} 2024. For both \texttt{quant-ph} and \nolinkurl{cond-mat.mes-hall}, the best-fitting change points then coincide with this date, while the improvement in the fit remains statistically significant. Thus, although the estimated change points depend on the allowed search interval, the statistical evidence for a change in slope persists under all the configurations considered here for these two subfields.

All these analyses are based on the original definition of solo-authored preprints, namely those with exactly one entry in the structured author list. In the following section, we examine how our results are affected by the possible presence of collective signatures among these entries.

\subsection{Effect of collective signatures}\label{sec:collective-results}
Of the 59,949 preprints with a single author entry, the strict and broad rules flag 3,418 and 3,589, respectively (5.70\% and 5.99\%). Of the 3,589 broad-rule matches, 3,566 (99.36\%) belong to \texttt{hep-ex}. Outside this category, only 23 of 55,034 single-entry records are flagged (0.042\%). The effect is therefore concentrated almost entirely in experimental high-energy physics. Over the full observation period, the original share in \texttt{hep-ex} is 4,915 of 10,804 preprints (45.49\%). Under the strict and broad rules, the counts fall to 1,498 (13.87\%) and 1,349 (12.49\%), respectively. Thus, more than two-thirds of the apparently solo-authored preprints in experimental high-energy physics are flagged as potentially collective publications. Figure~\ref{fig:monthly} shows the corresponding corrected trailing shares. Even under the broad rule, the share rises from 7.49\% in \ObsWindow{} 2025 to 11.04\% in \ObsWindow{} 2026.

Repeating the segmented analysis after applying either rule leaves the same seven categories statistically significant after Holm correction. The estimated break dates also remain unchanged outside \texttt{hep-ex}. In \texttt{hep-ex}, the fitted dates differ (August 2021, September 2025, and September 2021 for the original, strict, and broad series, respectively), but none is significant (adjusted $p=0.4082$, $0.3523$, and $0.2491$). The main statistical findings are therefore robust to the two rules used to identify collective signatures.

\section{Longitudinal composition of solo authorship}\label{sec:cohorts}

While the previous section examined how the share of solo-authored preprints evolves over time across different subject groups, we now investigate the publication histories of the author names contributing to this evolution. For this purpose, we perform a longitudinal analysis by tracing the earlier arXiv submissions associated with each author name appearing on solo-authored preprints in the two selected physics subfields.

In this analysis, we distinguish between the number of solo preprints associated with different types of publication histories and the number of author names appearing on a solo preprint for the first time. This distinction is important because the same author name can be associated with several solo preprints in a single year.

\subsection{Name-based longitudinal classification}
\label{sec:name-classification}

We reconstruct the earlier arXiv publication histories of the author names appearing on solo preprints in \texttt{quant-ph} and \nolinkurl{cond-mat.mes-hall}. The analysis includes 15,176 solo preprints submitted from January 2015 to \ObsLastMonth{} 2026, after excluding seven records with potential collective signatures or author entries that could not be interpreted as individual names. We date each record by its earliest recorded version-1 submission date.

For both the selection of solo preprints and the search for earlier records, we screen single-entry records for the following words or phrases in the raw or parsed author string, ignoring capitalization: collaboration, collaborations, consortium, working group, team, experiment, survey, collaborative, scientific collaboration, group of, or project. This rule was developed for the name-history analysis and differs from the broader rule described in Sec.~\ref{sec:collective-method}: it does not flag the word ``group'' on its own. We cannot match names without interpretable parsed surname and given-name fields.

To avoid treating purely formal variations in the spelling of an author name as distinct names, we apply a normalization procedure. We construct a name key from the first three parsed author fields, using an empty string if the third field is missing. For each field, we apply Unicode NFKC normalization, case folding, and whitespace adjustment. We preserve punctuation and field order, and do not assume that an initial corresponds to a particular given name. This procedure does not uniquely identify researchers: the same researcher may be associated with several name keys, while different researchers may share the same key. Our analysis therefore concerns the publication histories associated with recorded author names.

After normalization, we identify 7,369 distinct name keys associated with the 15,176 selected solo preprints. For each of these \emph{normalized names}, we search the entire arXiv snapshot for earlier submissions, including all subject categories and records submitted before 2015.

For each name $a$ and year $y$, we count the arXiv records submitted before January 1 of year $y$ with one author entry, $S_a^{<y}$, and those with more than one, $M_a^{<y}$, after applying the screening procedure described above. Based on these counts, we classify the author names into three groups, hereafter referred to as \emph{cohorts}, according to their previous publication histories:
\begin{equation}\label{eq:cohort}
G_a(y)=\begin{cases}
 A, & S_a^{<y}>0 \quad\text{(previously solo)},\\
 B, & S_a^{<y}=0,\ M_a^{<y}>0 \quad\text{(previously collaborative only)},\\
 C, & S_a^{<y}=M_a^{<y}=0 \quad\text{(no earlier arXiv record)}.
\end{cases}
\end{equation}
The cohort assigned to each name remains fixed throughout the year. Thus, all solo preprints associated with the same name during a given year contribute to the same cohort, even if its publication history changes during that year. This classification is used to study the composition of solo-authored output in Fig.~\ref{fig:cohorts}.

Separately, we identify the earliest recorded solo submission of each normalized name across the entire arXiv snapshot, regardless of subject category. We call this a first-solo event. Each name can contribute at most one such event, irrespective of how many solo preprints it subsequently produces. Unlike the annual cohort classification, the publication history associated with a first-solo event is evaluated on the date of the submission itself. This second classification is used in the analysis presented in Fig.~\ref{fig:firstsolo}.

Since we use submission dates rather than within-day timestamps, the order of submissions on the same day may be ambiguous. Only records strictly before the relevant submission date or year boundary count as earlier submissions.

\subsection{Evolution of author-history composition}

\begin{figure}[!t]
 \centering
 \includegraphics[width=\textwidth,keepaspectratio]{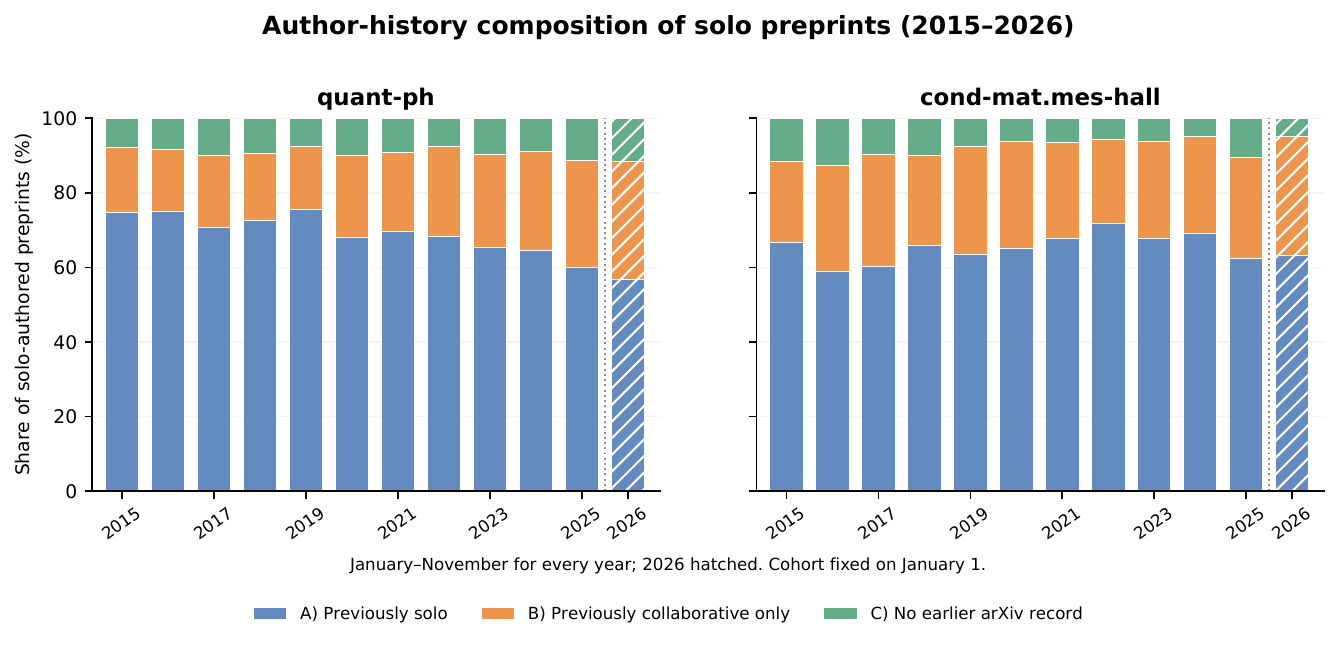}
 \caption{\textbf{Composition of solo-authored preprints by earlier arXiv publication history.} A: names with an earlier solo preprint in any arXiv category; B: names previously appearing only on coauthored preprints; C: names with no earlier arXiv record. Cohorts are defined on January 1 of each year. Percentages refer to preprints, not unique authors. All bars cover \ObsWindow{} of each year; hatching distinguishes 2026. The author names are not unique personal identifiers.}
 \label{fig:cohorts}
\end{figure}

Figure~\ref{fig:cohorts} shows the percentage of solo preprints associated with each cohort over \ObsWindow{} of each year from 2015 to 2026. All bars cover the same calendar months, with hatching distinguishing 2026. As in the preceding analysis, we count arXiv preprints irrespective of their subsequent publication in journals.

In \texttt{quant-ph}, the share of solo preprints associated with cohort B increases from 17.6\% in 2015 to 28.7\% in 2025 and 31.6\% in 2026. In \nolinkurl{cond-mat.mes-hall}, the corresponding shares are 21.9\%, 27.2\%, and 32.0\%. Nevertheless, cohort A still accounts for 56.8\% and 63.1\% of the screened solo preprints in the two subfields in 2026, respectively. These percentages refer to preprints, rather than distinct author names, and are based on the publication histories recorded at the beginning of each year.

To investigate how the contribution of each cohort changes in absolute terms, Table~\ref{tab:cohorts2026}(a) reports the mean monthly number of solo preprints associated with each cohort in 2025 and 2026, considering the same \ObsWindow{} period in both years. In \texttt{quant-ph}, cohort B contributes 337 of 1,175 solo preprints in 2025 and 751 of 2,378 in 2026. In \nolinkurl{cond-mat.mes-hall}, the corresponding numbers are 52 of 191 and 105 of 328. Thus, the contribution of cohort B increases both in absolute and relative terms. In \texttt{quant-ph}, this increase continues a longer-term trend already visible in Fig.~\ref{fig:cohorts} before 2026, whereas the earlier evolution in \nolinkurl{cond-mat.mes-hall} is less regular. These comparisons do not establish a distinct change in the contribution of cohort B in 2026.

Note that, in \texttt{quant-ph}, 2,380 preprints have one author entry in \ObsWindow{} 2026, but only 2,378 enter the present analysis, since two collective or uninterpretable entries are excluded.

Having compared the output associated with each cohort in the two years, we now examine how much each cohort contributes to the overall growth in solo-authored preprints. Let $S_{c,y,g}$ be the number of screened solo preprints associated with cohort $g$, defined at the beginning of year $y$, in category $c$ over the \ObsWindow{} period. The contribution of each cohort to the increase from 2025 to 2026 and the corresponding total net increase are
\begin{equation}\label{eq:cohort-growth}
 \Delta S_{c,g}=S_{c,2026,g}-S_{c,2025,g}\text{ with }g\in\{A,B,C\},\qquad\text{and}\qquad
 \Delta S_c=\sum_{g}\Delta S_{c,g}\,.
\end{equation}
Table~\ref{tab:cohorts2026}(b) reports the absolute contributions $\Delta S_{c,g}$ and, in parentheses, the corresponding relative contributions $100\Delta S_{c,g}/\Delta S_c$. The final column reports the mean monthly increase, $\Delta S_c/M$, with $M=\ObsMonths$.

\begin{table}[!htbp]
\centering\small
\caption{\textbf{Composition and growth of solo-authored output by publication-history cohort.} A: previously solo; B: previously collaborative only; C: no earlier arXiv record. Cohorts are defined on January 1 of each year according to Eq.~\eqref{eq:cohort}. Both years cover \ObsWindow{} ($M=\ObsMonths$). (a) Mean monthly number of screened solo preprints and percentage associated with cohort B. (b) Contribution of each cohort to the net increase in solo preprints from 2025 to 2026. Percentages in parentheses indicate the relative contributions to the total net increase. Boldface highlights the largest contribution in each category.}
\label{tab:cohorts2026}
\setlength{\tabcolsep}{0pt}
\begin{tabular}{@{}
 >{\raggedright\arraybackslash}p{0.32\columnwidth}
 >{\raggedleft\arraybackslash}p{0.10\columnwidth}
 >{\raggedleft\arraybackslash}p{0.115\columnwidth}
 >{\raggedleft\arraybackslash}p{0.115\columnwidth}
 >{\raggedleft\arraybackslash}p{0.115\columnwidth}
 >{\raggedleft\arraybackslash}p{0.115\columnwidth}
 >{\raggedleft\arraybackslash}p{0.12\columnwidth}
 @{}}
\multicolumn{7}{@{}l@{}}{\textbf{(a) Mean monthly number of solo preprints}} \\[4pt]
\toprule
Category & Year & A & B & C & Total & B share \\
\midrule
\texttt{quant-ph} & 2025 & 64.1 & 30.6 & 12.1 & 106.8 & 28.7\% \\
 & 2026 & 122.8 & 68.3 & 25.1 & 216.2 & 31.6\% \\
\addlinespace
\nolinkurl{cond-mat.mes-hall} & 2025 & 10.8 & 4.7 & 1.8 & 17.4 & 27.2\% \\
 & 2026 & 18.8 & 9.5 & 1.5 & 29.8 & 32.0\% \\
\bottomrule
\addlinespace[12pt]
\multicolumn{7}{@{}l@{}}{\textbf{(b) Net increase from 2025 to 2026}} \\[4pt]
\toprule
\multicolumn{2}{@{}l@{}}{Category} & A & B & C & Total & Total/mo. \\
\midrule
\multicolumn{2}{@{}l@{}}{\texttt{quant-ph}}
 & \textbf{646} & 414 & 143 & 1,203 & 109.4 \\
 & & \textbf{\scriptsize(53.7\%)} & \scriptsize(34.4\%) & \scriptsize(11.9\%) & & \\
\addlinespace
\multicolumn{2}{@{}l@{}}{\nolinkurl{cond-mat.mes-hall}}
 & \textbf{88} & 53 & $-4$ & 137 & 12.5 \\
 & & \textbf{\scriptsize(64.2\%)} & \scriptsize(38.7\%) & \scriptsize($-2.9$\%) & & \\
\bottomrule
\end{tabular}
\end{table}

The total number of solo preprints increases by 1,203 in \texttt{quant-ph} and by 137 in \nolinkurl{cond-mat.mes-hall}, corresponding to 109.4 and 12.5 additional preprints per month, respectively. Despite the increasing relative share of cohort B observed in Fig.~\ref{fig:cohorts} and Table~\ref{tab:cohorts2026}(a), cohort A contributes most to the overall growth in both subfields, accounting for 53.7\% and 64.2\% of the net increase, respectively. Cohort B also contributes substantially, while the contribution of cohort C is considerably smaller and becomes slightly negative in \nolinkurl{cond-mat.mes-hall}.

Taken together, cohorts A and B account for 88.1\% of the net increase in solo-authored preprints in \texttt{quant-ph} and for the entire growth observed in \nolinkurl{cond-mat.mes-hall}, where the contribution of cohort C decreases slightly. Thus, in both subfields, the growth in solo-authored output is predominantly associated with author names already present on arXiv at the beginning of each year, rather than with the entry of new names into the archive.

Since the cohorts are defined anew each year, these results describe how the growth in solo-authored output is distributed among the three cohorts, rather than individual transitions between them. Moreover, the same author name can contribute several preprints, so these results cannot be interpreted as changes in individual researchers' behavior. \ifnum\ObsMonths<12\relax Using all observed months (twelve in 2025 and \ObsMonthsText{} in 2026) yields qualitatively the same ordering of contributions to mean monthly growth.\fi

\subsection{Number and relative frequency of first-solo submissions}
\label{sec:firstsolo}

The previous analysis quantifies the contribution of different publication-history cohorts to the growth in solo-authored output. However, such growth may reflect different phenomena: author names already associated with solo preprints may contribute an increasing number of submissions, while other names may appear on solo preprints for the first time. To investigate the latter phenomenon independently of subsequent solo-authored output, we now focus on \emph{first-solo events}, counting each normalized name only once.

We consider the first-solo events defined in Sec.~\ref{sec:name-classification} that occur in either of the two selected subject categories. We retain the definitions of B (previously collaborative only) and C (no earlier arXiv record), but evaluate the publication history on the date of the first solo submission rather than at the beginning of the year. Consequently, the classification of a first-solo event may differ from the annual cohort assignment of the same name.

Of the 4,329 first-solo events identified in the two categories, only 50 (1.2\%) correspond to names with multiple solo preprints on their first-solo date. Since we cannot establish the chronological order of submissions within the same day, in these cases we order the arXiv identifiers of all corresponding solo preprints lexicographically and select the first one, regardless of subject category. This convention ensures a unique and reproducible selection, although the category assigned to these events may depend on the adopted rule. For the same reason, a coauthored preprint submitted on the first-solo date does not count as an earlier coauthored record.

Let $F_{c,y,g}$ be the number of distinct normalized names whose first solo submission occurs in category $c$ in year $y$, with earlier history $g\in\{B,C\}$, within the \ObsWindow{} observation window. Let $S_{c,y}$ be the total number of screened solo preprints in the same category and period, including all three year-start cohorts.

To quantify the evolution of first-solo events, we introduce two complementary quantities. The first is their mean monthly number,
\begin{equation}\label{eq:firstsoloaverage}
 \overline{F}_{c,y,g}=\frac{F_{c,y,g}}{M}\,,
\end{equation}
while the second is their relative frequency, expressed as the number of first-solo events per 100 solo preprints,
\begin{equation}\label{eq:firstsoloincidence}
 R_{c,y,g}=100\frac{F_{c,y,g}}{S_{c,y}},\qquad R_{c,y}=R_{c,y,B}+R_{c,y,C}\,.
\end{equation}
While $\overline{F}_{c,y,g}$ measures the absolute frequency of first-solo events, $R_{c,y,g}$ allows us to assess whether their number grows faster or more slowly than the overall solo-authored output. The latter quantity is calculated from the total counts over the observation window, rather than by averaging monthly ratios. It should not be interpreted as the probability that a researcher starts publishing alone.

\begin{figure}[!t]
\centering
\includegraphics[width=\textwidth,height=.73\textheight,keepaspectratio]{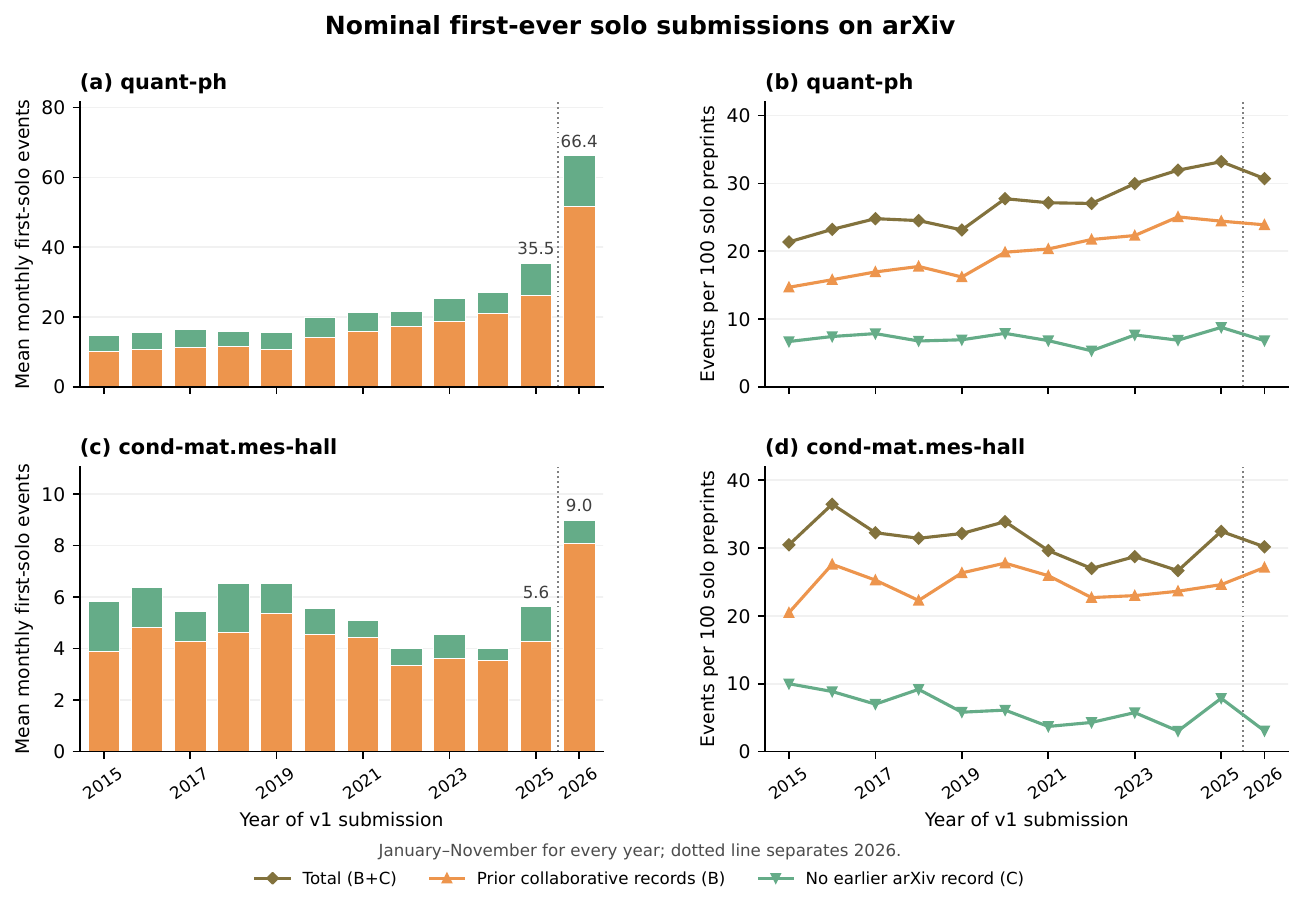}
\caption{\textbf{Number and relative frequency of first recorded solo submissions.} Panels (a,c): mean monthly number of first-solo events, $\overline{F}_{c,y,g}$, as defined in Eq.~\eqref{eq:firstsoloaverage}. Panels (b,d): relative frequency of first-solo events, $R_{c,y,g}$, expressed as the number of events per 100 screened solo preprints, as defined in Eq.~\eqref{eq:firstsoloincidence}. Orange (upward-pointing triangles) identifies type B events, while green (downward-pointing triangles) identifies type C events. The olive-brown curves (diamonds) represent the total relative frequency $R_{c,y}=R_{c,y,B}+R_{c,y,C}$. Publication histories are evaluated on the date of the first solo submission. All panels cover \ObsWindow{} of each year from 2015 to 2026; the vertical dotted lines separate the most recent year.}\label{fig:firstsolo}
\end{figure}

The results are presented in Fig.~\ref{fig:firstsolo}. Panels (a) and (c) show the mean monthly number of first-solo events, $\overline{F}_{c,y,g}$, as stacked bars, while panels (b) and (d) show the corresponding relative frequencies, $R_{c,y,B}$ and $R_{c,y,C}$, together with their sum $R_{c,y}$.

Between the matched observation windows of 2025 and 2026, the number of first-solo events increases from 390 to 730 in \texttt{quant-ph} and from 62 to 99 in \nolinkurl{cond-mat.mes-hall}, corresponding to increases of 87.2\% and 59.7\%, respectively. As shown in Fig.~\ref{fig:firstsolo}(a,c), the corresponding mean monthly counts rise from 35.5 to 66.4 and from 5.6 to 9.0. In both subfields, most first-solo events are associated with names with a previous history of collaborative submissions (type B). The percentage of type B events among all first-solo events increases from 73.6\% to 77.8\% in \texttt{quant-ph} and from 75.8\% to 89.9\% in \nolinkurl{cond-mat.mes-hall}.

A different picture emerges when considering the relative frequency of first-solo events. In \texttt{quant-ph}, the total number of events per 100 solo preprints increases from 21.36 in 2015 to 27.14 in 2021 and 27.04 in 2022, reaching 33.19 in 2025 before decreasing to 30.70 in 2026 (Fig.~\ref{fig:firstsolo}b). Notably, part of this increase is already visible in 2021, before the public release of ChatGPT. The long-term increase is mainly associated with type B events, whose relative frequency rises from 14.68 in 2015 to 20.32 in 2021 and 23.89 in 2026. In contrast, the relative frequency of type C events fluctuates between 5.32 and 8.77 over the observation period. In \nolinkurl{cond-mat.mes-hall}, the total relative frequency varies more irregularly between 26.67 and 36.46, while that of type C events generally decreases, from 10.00 in 2015 to 3.05 in 2026 (Fig.~\ref{fig:firstsolo}d).

Between 2025 and 2026, the relative frequency of first-solo events decreases in both subfields, by 2.49 and 2.28 events per 100 solo preprints in \texttt{quant-ph} and \nolinkurl{cond-mat.mes-hall}, respectively. In \texttt{quant-ph}, this decrease involves both types of events (B and C), whereas in \nolinkurl{cond-mat.mes-hall} the increase in the relative frequency of type B events is more than offset by the decrease in that of type C events.

Thus, although first-solo submissions become considerably more numerous in 2026, their number grows more slowly than the overall solo-authored output. In neither subfield does their relative frequency reach a historical maximum in 2026. \ifnum\ObsMonths<12\relax Using all available months instead of the matched observation windows yields qualitatively similar results.\fi

These findings are descriptive, as we have not performed a dedicated change-point test on the relative frequency of first-solo events. Moreover, their interpretation depends on the accuracy of name matching (Sec.~\ref{sec:identity}) and does not establish changes in individual researchers' publishing behavior.

\section{Discussion and methodological limits}\label{sec:discussion}

The preceding analyses provide two complementary perspectives on the recent growth in solo authorship: how its evolution differs across research subfields and how author names with different publication histories contribute to this growth. We now discuss these findings in the context of previous bibliometric studies, examine their implications for understanding recent changes in solo authorship, and consider the possible role of generative AI and alternative explanations. We also address the methodological limitations of our analysis and their implications for the interpretation of the results.

\subsection{Subfield heterogeneity and the scope of the comparison}

The recent increase in solo-authored arXiv preprints follows a long period of growing scientific collaboration. Earlier studies show declining shares of solo-authored journal articles and substantial differences across disciplines \citep{ThelwallMaflahi2022,Praus2025}. More recent work reports a partial recovery of solo authorship across research fields \citep{Matsui2026} and changes in arXiv submission and authorship patterns \citep{Contaldi2026,Alsudais2026}.

Alsudais reports that the share of solo preprints across arXiv rises from 11.14\% in the third quarter of 2025 to 17.01\% in the same quarter of 2026.
A separate analysis of the increase between the first quarters of 2025 and 2026 shows that it is almost entirely explained by increases in solo-authorship shares within broad subject categories, rather than by changes in the relative sizes of those categories \citep{Alsudais2026}.
This does not tell us which author names or publication histories contribute to the increase. Contaldi finds particularly strong growth in solo output in condensed matter and mathematics, using subject-group queries that include cross-listings and exclude computer-science listings from the non-CS groups \citep{Contaldi2026}. Our analysis complements these studies by using mutually exclusive primary-category groups, monthly data since 2015, and a finer division of physics subfields.

In the main analysis of peer-reviewed publications, Matsui finds almost no change in the trend of solo authorship around 2022 for Physics and Astronomy as a whole \citep{Matsui2026}. Our results for \texttt{quant-ph} and \nolinkurl{cond-mat.mes-hall} show marked recent increases following different earlier trends, while several other subfields show weaker or less consistent changes. These findings do not contradict Matsui's results, since the studies cover different sets of publications, subject classifications, transition windows, and observation periods. Rather, they show why trends observed in a broad field should not be assumed to apply to every subfield.

The progressive decline in the share of solo-authored preprints observed in \texttt{quant-ph} before 2025 (Fig.~\ref{fig:monthly}) is consistent with the broader evolution of quantum research over the past decade. In particular, \citet{CondeTorres2026} document the rapid growth of quantum computing research since 2015 and its shift toward increasingly experimental, applied, and interdisciplinary activities. They discuss how the growing complexity of quantum technologies requires complementary expertise and favors scientific collaboration.

The segmented fits help describe changes in trends, but the estimated change points do not necessarily correspond to specific events in scientific practice. Since our model represents the temporal evolution of the underlying trend through two linear segments, a gradual variation in slope may also be approximated by a single change point, even in the absence of an abrupt transition. Furthermore, when the estimated change point lies near the end of the search interval, fewer subsequent observations are available to characterize the new trend. In particular, when the optimal change point coincides with the upper boundary of the search interval (as indicated by asterisks in Table~\ref{tab:breaks}), a later change point cannot be ruled out. The estimated dates should therefore be interpreted with greater caution than the statistical evidence for changes in trends. Five subject groups remain statistically significant across all configurations tested, whereas the results for other groups are more sensitive to the choices made in the analysis.

\subsection{Publication histories and first-solo submissions}

The distinction between the number of solo preprints and the number of first-solo events is essential for interpreting the recent growth in solo authorship. Figures~\ref{fig:cohorts} and \ref{fig:firstsolo} address two complementary aspects of this phenomenon:
\begin{itemize}
    \item \textbf{Solo-authored output (Fig.~\ref{fig:cohorts} and Table~\ref{tab:cohorts2026}):} we count all solo preprints and classify them according to the publication history of the associated author name at the beginning of each year. The same name can therefore contribute several times.
    \item \textbf{First-solo events (Fig.~\ref{fig:firstsolo}):} we count only the first recorded solo submission associated with each normalized name and classify it according to its publication history at the time of that submission. Each name can therefore contribute at most one event over the entire observation period.
\end{itemize}
The former analysis characterizes the composition of solo-authored output, whereas the latter characterizes entry into solo authorship independently of subsequent solo submissions associated with the same name.

Regarding solo-authored output, names with earlier solo submissions (cohort A) contribute most to the recent growth. Together, cohorts A and B account for 88.1\% of the net increase in \texttt{quant-ph} and fully account for the observed growth in \nolinkurl{cond-mat.mes-hall}, where the contribution of cohort C decreases slightly (Table~\ref{tab:cohorts2026}(b)). Thus, the growth is predominantly associated with names already present on arXiv rather than with the entry of new names into the archive. This is a description of the contributions of the three cohorts, not an estimate of changes in the behavior of a fixed group of researchers.

Names with earlier coauthored but no solo submissions (cohort B) contribute both a greater number and a greater share of solo preprints in \ObsWindow{} 2026 than in the same months of 2025. In \texttt{quant-ph}, this increase follows a longer-term trend, while in \nolinkurl{cond-mat.mes-hall} the earlier changes are less regular. We cannot therefore conclude that 2026 marks a distinct change in the likelihood that previously collaborative researchers publish alone.

Turning to first-solo events, their number increases considerably from 2025 to 2026 in both subfields, but less rapidly than the overall number of solo preprints. The increase in the absolute number of events is therefore not accompanied by an increase in their relative frequency. In \texttt{quant-ph}, the relative frequency of first-solo submissions had already started to rise before late 2022, mainly because of the contribution of type B events. In \nolinkurl{cond-mat.mes-hall}, the total relative frequency fluctuates, while the contribution of type C events generally decreases. We have not tested whether the decreases in the 2025--2026 ratios are statistically significant. Moreover, these ratios cannot be interpreted as individual transition probabilities.

This distinction is also important when comparing our work with studies of individual publication histories \citep{KwiekRoszka2022,Lazebnik2025,Matsui2026}. Matsui estimates the annual probability that an active author publishes at least one solo paper, given the number of preceding active years without solo publications. Larger history thresholds approximate entry into solo authorship among these selected active authors \citep{Matsui2026}. Our analysis instead relates the number of first-solo events to the total number of solo preprints, rather than to the number of researchers who might publish their first solo paper. The individual probability may increase even if the number of first-solo events per solo preprint remains constant or decreases, provided that solo output grows sufficiently rapidly. Our results therefore neither replicate nor refute Matsui's estimates. In addition, cohort A can grow over time as names with earlier first-solo submissions enter it. Growth in the output of A does not necessarily mean that the same individuals have become more productive. Finally, previous coauthorship does not necessarily imply previous participation in manuscript writing, since research tasks are distributed unevenly among coauthors \citep{Lariviere2016,HaeusslerSauermann2020}.

\subsection{Generative AI and alternative explanations}

The recent increase in solo authorship coincides with the spread of generative AI, which may assist researchers not only in manuscript preparation but also in coding, mathematical reasoning, and data analysis. In addition to the public release of ChatGPT in late 2022, Contaldi points to the emergence of more capable agentic tools in late 2025 as a possible factor in the acceleration of arXiv submissions during 2026 \citep{Contaldi2026}. These are distinct technological developments, whose effects cannot be isolated through our analysis of submission trends. Studies of scientific writing have documented linguistic changes and increasing estimates of the proportion of text modified by LLMs \citep{Bao2025,Liang2025}. Liang and colleagues also report an association between higher preprint-submission frequency and greater estimated LLM modification of computer-science papers \citep{Liang2025}.

The possible effect of LLMs on scientific productivity remains a matter of debate. Kusumegi and colleagues report higher publication output after inferred LLM adoption \citep{Kusumegi2025}. Renault and colleagues, however, show that using the first paper detected as LLM-assisted to define the adoption date can generate an apparent increase in productivity even in the absence of a genuine effect \citep{Renault2026}. Their criticism concerns the methodology used to infer productivity gains rather than the possibility that such gains exist.

In this context, two findings of our analysis are particularly relevant. First, most of the additional solo preprints are associated with author names already present on arXiv, with the largest contribution coming from names with a previous history of solo submissions. Second, although first-solo events become considerably more numerous in 2026, their relative frequency decreases in both subfields. These findings are consistent with a scenario in which new tools facilitate solo-authored output among existing contributors. They are also compatible with changes in the size and composition of the cohorts, submission practices, the growth of research fields, or the concentration of output among particularly prolific names. Since our dataset contains no information on individual AI use, these explanations cannot be disentangled.

A further question concerns the nature of the scientific contributions underlying the recent growth in solo authorship. Generative AI may facilitate theoretical and computational research differently from experimental research, where the acquisition of new data may require dedicated instrumentation, laboratory infrastructure, and complementary technical expertise. It would therefore be particularly interesting to establish whether the growth in solo-authored output is concentrated in theoretical and computational studies or also extends to contributions reporting original experimental results.

Since the arXiv metadata do not explicitly distinguish experimental from theoretical or computational contributions, we explored a text-classification procedure based on AI-assisted annotations of titles and abstracts from an earlier snapshot of the two selected subfields. We distinguished contributions reporting new experimental data, theoretical or computational studies without new experimental data, reviews, and contributions whose nature could not be reliably established. Although most solo-authored preprints were provisionally classified as theoretical or computational, the estimated proportion of experimental contributions was sensitive to the classification procedure. References to previously published experimental data or proposals for future experiments may generate false positives, whereas newly acquired experimental data may not be explicitly identified as such in the abstract, leading to false negatives. Establishing reliable temporal trends would therefore require independent expert validation, including full-text examination of ambiguous cases. We consequently leave the question of whether the recent growth in solo authorship is concentrated in particular research types open for further investigation.

The relationship between generative AI and scientific collaboration is also more complex than the distinction between solo-authored and coauthored publications might suggest. Using CRediT contribution statements from multi-authored PLOS ONE articles, Bianchini and Coroama find less overlap in contributions and greater task specialization within teams after the spread of LLMs, particularly in newly formed teams \citep{BianchiniCoroama2026}. Although their study excludes single-author articles and does not directly observe individual LLM adoption, it provides a broader context for understanding possible changes in the organization of scientific work. Fourie finds that economics working papers disclosing operational AI use acknowledge more named research assistants and tend to be longer than other papers by the same economist \citep{Fourie2026}. Rather than simply replacing human contributions, AI may also change the scope of research projects and the distribution of tasks among the people involved. Researchers may depend less on coauthors for some tasks while continuing to benefit from other forms of human assistance. A solo signature describes who receives authorship credit, not whether all the research was conducted alone.

\subsection{Observational limitations}

Our observations for 2026 end in \ObsLastMonth{}. To ensure comparability across years, we restrict annual comparisons to the same calendar months. \ifnum\ObsMonths<12\relax We do not extrapolate beyond the available data.\fi Although trailing twelve-month shares can be calculated throughout the observation period once twelve months of data are available, seasonality and the choice of endpoint may affect short-term comparisons. Another factor potentially affecting recent submission trends is the limit of two new submissions per submitting account per month introduced by arXiv on 1 October 2026 \citep{ArxivRateLimit2026}. The limit applies to submitting accounts rather than credited authors. As Alsudais notes, a research team may be able to distribute submissions among different accounts, whereas a solo author has less flexibility \citep{Alsudais2026}. This policy could therefore affect solo and coauthored submissions differently, although its impact cannot be quantified from the available data.

A further limitation concerns the identification of individual researchers. The structured author fields contain names rather than unique personal identifiers. Different researchers may share the same name, while variations in the name of a single researcher may lead us to identify a first-solo event that does not correspond to their actual first solo submission \citep{SmalheiserTorvik2009}. Additional information, such as institutional affiliations, ORCID identifiers, coauthorship networks, and research topics, could improve author name disambiguation. Institutional affiliations, in particular, could help distinguish homonymous researchers and associate different name variants with the same individual. However, affiliation information is not systematically available in the arXiv metadata, and researchers may change institutions or hold multiple affiliations. A targeted check of name variants is described in Sec.~\ref{sec:identity}, but it cannot resolve all author identities.

A related but distinct issue concerns the presence of collective author entries. Alsudais finds that removing flagged collective entries from the solo count has little effect on the archive-wide reversal of solo-authorship trends \citep{Alsudais2026}. Our results (Sec.~\ref{sec:collective-results}) show that their effect can nevertheless be substantial within an individual subject category, as illustrated by \texttt{hep-ex}. Outside this category, potential collective signatures are rare, and the same subject groups remain statistically significant under both screening rules. Although these rules may generate false positives and false negatives, the comparison between the original and screened results provides an indication of the sensitivity of our findings to the presence of collective signatures. The screening rules used in the aggregate and longitudinal analyses serve different purposes and do not constitute procedures for identifying individual researchers.

Additional limitations arise from the nature of the available arXiv metadata. Although we date each preprint by its first recorded submission, the dataset does not provide a separate author list for each version. Consequently, changes in authorship after the initial submission may affect both the monthly authorship statistics and the reconstructed publication histories. Moreover, archive coverage, name ambiguity, and researchers' participation in arXiv may evolve over time, potentially introducing biases whose magnitude and direction are not constant throughout the observation period.

Finally, our analysis concerns preprints submitted to arXiv, irrespective of their subsequent publication in peer-reviewed journals. It therefore characterizes submission and authorship patterns within this archive, rather than scientific production as a whole, and does not provide a measure of scientific quality or of the extent to which the research was conducted independently.

\section{Author-name screening and sensitivity analysis}\label{sec:identity}

The identification of first-solo events relies on the normalization of recorded author names rather than on the identification of individual researchers. Variations in the spelling of a name, as well as changes of surname following marriage or for other personal reasons, may therefore generate false first-solo events, while homonyms may lead to the merging of publication histories associated with different individuals. Surname changes are particularly challenging for longitudinal bibliometric analyses and may disproportionately affect female researchers \citep{PellackKappmeyer2011}. To investigate the sensitivity of our results to variations in recorded names, we searched for earlier solo preprints associated with alternative spellings, accents, punctuation, or abbreviations of given names. However, this procedure cannot systematically detect changes of surname.

Using an earlier version of the dataset, we screened the first-solo events identified in 2023, 2025, and January--October 2026 in the two selected subfields, searching for earlier solo submissions across all arXiv categories. We examined a stratified sample of 215 candidate first-solo events (214 selected probabilistically and one deliberately included), together with 48 control cases with earlier solo records under the same normalized name. Bibliographic metadata and information available on the corresponding arXiv pages provided additional evidence for assessing possible matches. While some cases showed strong evidence of earlier solo submissions under alternative name formats, other suggested matches corresponded to different individuals.

To assess whether the observed increase in first-solo events persists after excluding potentially ambiguous cases, we restricted the analysis to names for which the screening procedure did not suggest an earlier solo submission under an alternative name format. Considering January--October of each year, the resulting counts for 2023, 2025, and 2026 are 136, 206, and 356 in \texttt{quant-ph}, compared with the original counts of 245, 338, and 631. In \nolinkurl{cond-mat.mes-hall}, the corresponding restricted counts are 23, 28, and 50, compared with the original counts of 43, 53, and 89. Thus, the increase in the absolute number of first-solo events from 2025 to 2026 persists in both subfields under this additional screening criterion.

This analysis should be regarded as a sensitivity check rather than a complete author name disambiguation procedure. A suggested match may correspond to a different individual, while the absence of a suggested match does not exclude the existence of an earlier solo submission under another name format. The screening does not provide an estimate of the person-level misclassification rate. We therefore retain the original name-based event counts in Fig.~\ref{fig:firstsolo}.

Changes of surname represent a particularly challenging source of ambiguity, since they may not be detected by procedures based on name similarity. In some cases, such changes can be identified by comparing the author lists of arXiv preprints with those of their corresponding journal publications. Combining this information with persistent author identifiers, institutional affiliations, and coauthorship networks could provide a complementary strategy for improving the reconstruction of individual publication histories.

\section{Conclusions}

The recent rise in solo-authored arXiv preprints is not a homogeneous phenomenon across research fields. Our analysis complements earlier studies by examining the evolution of solo authorship across individual physics subfields and investigating the publication histories of the author names contributing to this growth.

Seven of the ten subject groups investigated show statistically significant changes in solo-authorship trends under the main statistical model, and five remain significant across all the alternative configurations tested. Excluding potential collective signatures from the solo-preprint count preserves the main statistical findings but substantially reduces the estimated solo-authorship share in experimental high-energy physics. These results highlight the importance of both disciplinary resolution and the treatment of collective author entries when investigating changes in authorship patterns.

The longitudinal analysis of \texttt{quant-ph} and \nolinkurl{cond-mat.mes-hall} reveals that most of the growth in solo-authored output between the matched \ObsWindow{} periods of 2025 and 2026 is associated with author names already present on arXiv. Names with a previous history of solo submissions provide the largest contribution to this growth, while names previously associated exclusively with collaborative submissions account for an increasing share of solo-authored preprints.

An important distinction emerges between the overall growth in solo-authored output and the increase in first-solo events. Although first-time solo submissions become considerably more numerous in 2026, their number grows more slowly than the overall number of solo-authored preprints. Consequently, their relative frequency decreases in both subfields. In quantum physics, this relative frequency had already increased before the public release of ChatGPT in late 2022, whereas its evolution in mesoscale and nanoscale physics is more irregular. A targeted sensitivity analysis on the earlier January--October comparison further shows that the growth in the absolute number of first-solo events persists when excluding names for which possible earlier solo submissions under alternative name formats are suggested (Sec.~\ref{sec:identity}).

Taken together, our findings show that the recent growth in solo authorship involves changes in the contributions of author names with different publication histories. Although these changes are compatible with the possibility that generative AI facilitates solo-authored scientific output, they do not establish a causal relationship or demonstrate changes in individual researchers' publishing behavior.

Further investigations combining more comprehensive author disambiguation, research-type classification, and direct information on the use of generative AI could help clarify the mechanisms underlying these changes. Distinguishing between the growth of solo-authored output and the first recorded solo submissions of author names represents an important step toward understanding how emerging technologies may reshape scientific collaboration and publication practices.

\backmatter
\bmhead{Statements and Declarations}
\noindent\textbf{Funding.} No funding was received for conducting this study.\par
\noindent\textbf{Competing interests.} The author declares no relevant financial or non-financial competing interests.\par
\noindent\textbf{Data and code availability.} The arXiv metadata analyzed in this study are publicly available through the Cornell University arXiv dataset hosted on Kaggle (\url{https://www.kaggle.com/datasets/Cornell-University/arxiv}). The processed data and Python scripts supporting the results of this study are available from the corresponding author upon reasonable request.\par
\noindent\textbf{Author contributions.} Claudio Guarcello conceived and designed the study, performed and reviewed the analyses, prepared the figures, and wrote and revised the manuscript.\par
\noindent\textbf{Declaration of generative AI assistance.} OpenAI ChatGPT was used during 2026 to assist with the development and review of Python analysis scripts, the exploration of methodological choices, the review of relevant literature, and manuscript drafting, organization, and language editing. The final selection of methods, interpretation of results, verification of citations, and scientific conclusions remain the responsibility of the author.\par

\end{document}